# Learning a Low-Dimensional Latent Space for Casimir Interactions

**Hideo Iizuka,[1]* Shanhui Fan[2]†**

***[1]Toyota Central R&D Labs., Inc., Nagakute, Aichi 480 1192, Japan.***

***[2]Department of Electrical Engineering, Ginzton Laboratory, Stanford University, Stanford, California 94305, USA.***

**Corresponding authors**

***hiizuka@mosk.tytlabs.co.jp**
**†shanhui@stanford.edu**

## Abstract

Casimir forces arise from quantum electromagnetic fluctuations and depend in a complex fashion on the dielectric response of interacting materials across a broad frequency range. Here, we use an autoencoder to identify a low-dimensional representation of this complex dependence. For parallel plates, a two-dimensional latent space suffices to reconstruct the force as a function of plate separation across a wide range of material permittivity spectra. This representation uses fewer parameters than previously proposed empirical permittivity models. The two latent coordinates correlate with pole parameters in the permittivity models, linking the learned representation to the materials’ dielectric response. This compact representation could guide the design and control of Casimir forces. Our findings suggest that quantum-fluctuation phenomena in general may admit low-dimensional descriptions.

# Introduction

Much of the theoretical efforts in science are to identify the important degrees of freedom that underly complex physical phenomena. Such efforts are usually carried out with great human intuition. In recent years, however, the development of machine learning has provided new opportunities. Machine learning allows the discovery of low dimensional representation from high dimensional complex data in a systematic fashion (*1-3*). Earlier works utilize techniques such as principal component analysis (PCA) (*4,5*) and linear discriminant analysis (LDA) (*6,7*). More recently, great advances have been made in the use of autoencoders (*8,9*), where one uses a neural network consisting of a middle layer with small number of neurons between the input and output layers. By seeking to reconstruct input data on the output layer with such a neural network, the neuron response of the middle layer then describes a low-dimensional latent space that captures the essence of high-dimensional data. The technique of autoencoder has been successfully applied to denoising (*10,11*), anomaly detection (*12,13*), and discovering governing equations and coordinates (*14*).

In this paper, we seek to identify a low-dimensional latent space that governs the behavior of Casimir forces. Casimir forces are interaction forces between objects that arise from quantum fluctuations (*15-25*). Such force is of great importance in fundamental physics and finds applications in micromechanical systems (*26,27*), sensing (*28*), material permittivity characterization (*29,30*), and new force search (*31*). The Casimir forces have complex dependency on the geometry and the electromagnetic properties of the objects. In particular, the force depends on the permittivities of the objects over a broad frequency range from far infrared to ultraviolet. Within such a frequency range, the material permittivities typically vary substantially. The dependency of Casimir force on the material permittivity spectrum therefore represents a high-dimensional complex data. Discovering a low-dimensional representation for such dependency may significantly advance the understanding and the applications of Casimir forces. Towards this end, by human empirical observations, Refs. (*32,33*) show that the Casimir force for a wide range of materials can be described with a universal permittivity function having only a few independent parameters. But there has not been a systematic effort towards identifying the latent space for Casimir forces using machine learning approaches.

Here, using an autoencoder, we show that in a geometry consisting of parallel plates, the behavior of Casimir forces can be reconstructed with only a two-dimensional latent space. The dimensionality of our discovered latent space is lower than the number of independent parameters observed in previous works (*32,33*). We show the correlation of the two latent coordinates with the pole parameters of the permittivity models. Our work indicates that the complex dependency of the Casimir forces on the gap distance and material properties can be described with a very small number of parameters. This understanding may facilitate the design and control of Casimir forces for various applications. More broadly, our results may indicate the existence of low-dimensional description for a broad range of quantum fluctuation phenomena.

# Results

## *Model system for Casimir forces*

We consider Casimir forces in a system consisting of two parallel plates (plates 1 and 2) separated by the vacuum gap distance $d$, as shown in Figure 1. We assume nonmagnetic isotropic materials. The permittivity of plate 1 is given by the $N$-pole Lorentz Drude model, and is expressed on the imaginary frequency axis (*34*)

$$\epsilon_d(i\xi) = 1 + \sum_{n=1}^{N_p} \frac{\omega_{p,n}^2}{\omega_{0,n}^2 + \xi^2 + \xi\gamma_n}, \tag{1}$$

where $\omega_{0,n}$, $\omega_{p,n}$, and $\gamma_n$ are the resonance frequency, plasma frequency, and damping rate for the $n^{th}$ pole, and $N_p$ is the number of poles. $\xi$ is the imaginary frequency and is related to real frequency $\omega$ by $\omega = i\xi$. The permittivity of plate 2 is gold.

The Casimir force in the system of Figure 1 is calculated from the Wick rotation approach (*35,36*)

$$P(d) = \int_0^\infty k_\parallel dk_\parallel \frac{k_B T}{\pi} \sum_{v=p,s} {\sum_{u=0}^{\infty}}' q_{0,u} \frac{r_{1,v}(i\xi_u, k_\parallel) r_{2,v}(i\xi_u, k_\parallel) e^{-2q_{0,u}d}}{1 - r_{1,v}(i\xi_u, k_\parallel) r_{2,v}(i\xi_u, k_\parallel) e^{-2q_{0,u}d}}, \tag{2}$$

where $k_\parallel$ is the lateral wavevector component and $k_B$ is the Boltzmann constant. The longitudinal wavevector component has the form of $q_{0,u} = \sqrt{\left(\frac{\xi_u}{c}\right)^2 + k_\parallel^2}$ with $\xi_u = \frac{2\pi u k_B T}{\hbar}$, where $\hbar$ and $c$ are the reduced Planck constant and the speed of light. $r_{1,v}$ and $r_{2,v}$ are the Fresnel reflection coefficients from the vacuum gap region to plate 1 with permittivity $\epsilon_d(i\xi)$ and plate 2 with gold, respectively, for $v = p$ or $s$ polarization. The prime on the summation denotes that the $u = 0$ term is divided by two. We assume room temperature $T = 300K$. From Eqs. (1) and (2), Casimir forces with variation of gap distance $d$ are calculated for various choices of materials for plate 1. Referring a recent experimental work of Ref. (*37*), the gap distance $d$ is varied in a range of $30nm$ to $300nm$.

### ***Autoencoder architecture***

The autoencoder architecture in Figure 1 consists of an input layer ($L$-dimensional vector $\boldsymbol{X}$**,** where $L$ is the number of different gap spacing considered), several hidden layers, and output layer ($L$-dimensional vector $\widehat{\boldsymbol{X}}$). The architecture is symmetric for the input and output layers, with the middle hidden layer having two neurons. Throughout this study, the derivative of the normalized Casimir force, i.e., $\frac{\partial \tilde{P}}{\partial z}$ with $\tilde{P} = P/P_P$ and $P_P = \frac{\hbar c \pi^2}{240 d^4}$, which is the Casimir force between two plates of perfect electric conductor at the same distance $d$, at various distances is used for the input data $\boldsymbol{X}$ of the neural network architecture. Below, $\frac{\partial \tilde{P}}{\partial z}$ is referred to as differential normalized Casimir force, or differential force in short. Note that the derivative of Casimir forces is obtained directly in the measurement of Refs. (*37,38*). The main result of this paper is that differential normalized Casimir forces with variation of gap distance $d$ can be reconstructed in the output layer as $\widehat{\boldsymbol{X}}$, even when the middle hidden layer has only two neurons. The latent space is correlated with the pole parameters of a two-pole model that has been previously used to describe Casimir forces (*32*). The dimension of the latent space, however, is smaller than the number of parameters in the two-pole model. Related to our work here, neural networks have been recently used to solve the inverse problem for Casimir forces, i.e. to reconstruct the permittivity function from the gap size dependency of the Casimir forces (*29,30*). But the objectives of Refs. (*29,30*) and hence the neural network architectures used differ from our present work here.

To illustrate our scheme, we select six materials; silicon dioxide ($SiO_2$) and aluminum nitride (AlN) as insulators, silicon (Si) and germanium (Ge) as semiconductors, and platinum (Pt) and gold (Au) as conductors. Their permittivities on the real frequency axis are taken from Ref. (*39*) for $SiO_2$, AlN, Si, Ge, and Pt, with additional low frequency range of the permittivity of AlN from Ref. (*40*). Pole parameters $\omega_{0,n}$, $\omega_{p,n}$, and $\gamma_n$ in Eq. (1) are determined from curve-fitting with pole numbers of $N_p = 8$ for $SiO_2$, 6 for AlN, 8 for Si, 9 for Ge, and 6 for Pt. (Pole parameters are found in Table S1.) The permittivity of Au is modeled as the Drude model with a plasma frequency of $9eV$ and a damping rate of $0.035eV$(*34*), as a reference. The curve fitting in general reproduces the permittivity on the real frequency axis for all these materials very well, as shown in Figure S1 in the supplementary materials.

For each of the six materials, we construct a corresponding material group where the pole parameters are randomly varied around the values of the material to generate 500 data incidences of permittivity spectra. The six material groups thus contain a total of 3000 data incidences of permittivity spectra. (The variation ranges of pole parameters are found in Table S2.) Adequate range of the variation allows accurate prediction performance of the autoencoder with sufficiently large number of input data incidences from a calculation viewpoint, as well as the prediction of slightly deviated permittivities that depend on material and fabrication conditions from a practical viewpoint. Using Eq. (2) with the permittivity spectra, Casimir forces with variation of gap distance $d$ are calculated. Then, $N_{TR} = 2400$ data incidences of the differential normalized Casimir forces are used for training the neural network, and $N_{TS} = 600$ data incidences of the differential forces are used for testing, i.e., evaluating the prediction performance of the gap distance dependency of differential forces. In the training process, a batch of incidences is randomly selected from the training data set in each epoch. The back-propagation algorithm (*41*) is employed to determine weight coefficients between neurons so that the cost function $E = \sum_{m=1}^{M} \sum_{l=1}^{L} \left(x_{m,d_l} - \hat{x}_{m,d_l}\right)^2$ is minimized, where $x_{m,d_l}$ and $\hat{x}_{m,d_l}$ are the true and predicted differential force values at a gap distance of $d_l$ respectively, for the $m^{th}$ incidence in the batch having size $M$. Weight coefficients are updated by $N_{TR}/M$ times in one epoch. The training process ends when the variation of the weight coefficients between epochs is sufficiently small.

### ***Reconstructing distance dependency of differential normalized Casimir forces through two neurons***

Using the autoencoder architecture of Figure 1 with the $N_{TS} = 600$ data incidences of differential normalized Casimir forces, prediction characteristics are obtained and shown in Figures 2 and 3. Figure 2(a) shows the prediction performance of differential forces with the predicted output data $\hat{\boldsymbol{X}}$ and true input data $\boldsymbol{X}$, where 12000 data points ($L \times N_{TS} = 20 \times 600$) are plotted. Those data points are along the linear line, indicating that differential force values are excellently reconstructed. For quantitative evaluation, the root mean square error (RMSE) is defined by $\sqrt{\sum_{j=1}^{N_{TS}} \sum_{l=1}^{L} \left(x_{j,d_l} - \hat{x}_{j,d_l}\right)^2 / (LN_{TS})}$. A RMSE of $0.0135m^{-1}$ is obtained in Figure 2(a). (The hyperparameters are found in the section of Materials and Methods.)

Figure 3(a)-(f) show the distance dependency of differential normalized Casimir forces for the six materials. The predicted differential forces (solid lines, $\widehat{\boldsymbol{X}}$) excellently agree with the true values (symbols, $\boldsymbol{X}$) in the six panels. For Si, Ge, Pt, and Au in Figure 3(c)-(f), the differential force $\frac{\partial \tilde{P}}{\partial z}$ increases with increasing distance $d$, and then decreases. For $SiO_2$ (Figure 3(a)) and AlN (Figure 3(b)), the differential force $\frac{\partial \tilde{P}}{\partial z}$ has a maximum value around $d = 40nm$, and then gradually decreases from the maximum value with increasing distance $d$. In the distance range of $30nm \leq d \leq 300nm$, Casimir forces dominantly arise from poles in the ultraviolet region for the six materials. The gradual decrease of $\frac{\partial \tilde{P}}{\partial z}$ observed for $SiO_2$ and AlN comes from the contribution of poles in the infrared region, which is pronounced with increasing distance $d$. (See Figure S2 with Table S3.)

Figure 2(b) shows magnitudes of the latent coordinates $Z_1$ and $Z_2$ of neurons 1 and 2 for the $N_{TS} = 600$ testing data set in the latent space. Large black symbols correspond to the six materials, and colored same symbols correspond to the material groups. We observe the classification of the material groups from differential forces. The $SiO_2$ group as an insulator and the Au group as a conductor are located the farthest away in the latent two-dimensional $Z_1$-$Z_2$ space. The Si and Ge groups lie very close each other, and away from the $SiO_2$ and Au groups. The AlN group is an insulator and also a wide bandgap semiconductor with $5.8 - 6.2eV$ bandgap (*39*), which lies between the groups of $SiO_2$ and Si/Ge. The Pt group is a conductor having interband transitions in a range of $6.3eV$ to $10.8eV$ (*42*), located near the Au group at the side of the Si/Ge groups. This result indicates the capability of material classification using the latent coordinates, even in the presence of fluctuations of material properties.

### *A lossless two-pole Lorentz model for the description of Casimir forces*

From the results above, one may naturally ask, what is the physical interpretation of the latent coordinates $Z_1$ and $Z_2$? In a previous work (*32*), it was shown that the behavior of the Casimir force for a wide variety of materials can be accounted for by describing the permittivity of these materials with a lossless two-pole Lorentz model. Here we introduce this model. In the next section, we show that the latent coordinates are strongly correlated with the pole parameters of the lossless two-pole permittivity model of Ref. (*32*).

A lossless two-pole Lorentz model consists of four pole-parameters $\left(\omega_{01,eq}, \omega_{p1,eq}, \omega_{02,eq}, \omega_{p2,eq}\right)$, where $\omega_{01,eq} < \omega_{02,eq}$. Note that the permittivity model with negligibly small $\omega_{01,eq}$ can represent a Drude term. To recover the four parameters used in such a model, we use a standard neural network architecture consisting of an input layer ($L_I$-dimensional vector $\boldsymbol{X}$), several hidden layers, and output layer ($4$-dimensional vector $\boldsymbol{Y}$) (Figure 4). Differential forces $\frac{\partial \tilde{P}}{\partial z}$ with variation of gap distance $d$ are input into the neural network, as the same as the autoencoder case. The neural network outputs the four pole-parameters in the output layer.

To train the neural network, firstly, $2400$ data incidences of two-pole parameters are randomly generated, and permittivity spectra are calculated using Eq. (1). (The variation ranges of the parameters are provided in Table S4.) Then, $N_{TR} = 2400$ data incidences of Casimir forces are calculated using Eq. (2) with the permittivity spectra. In the training process, weight coefficients between neurons are determined so that the cost function $E =$ $\sum_{m=1}^{M} \sum_{l=1}^{4} \left( log(y_{m,l}) - log(\hat{y}_{m,l}) \right)^2$ is minimized, where $y_{m,l}$ and $\hat{y}_{m,l}$ are the true and predicted $l^{th}$ pole-parameter values for the $m^{th}$ incidence in the batch having size $M$. After the training is completed, the same $N_{TS} = 600$ testing data incidences of differential forces, which were used for the autoencoder of Figure 1, are input into the neural network of Figure 4, and then pole parameters are predicted. (The hyperparameters are found in the section of Materials and Methods.)

Figure 5(a)-(f) show the predicted permittivity spectra using the two-pole model, and true permittivity spectra on the imaginary frequency axis for the six materials. The predicted permittivity spectra (solid lines) are calculated from two-pole parameters (Table S5) of permittivities obtained from the neural network of Figure 4, and the true permittivity spectra (symbols) are based on $N$ poles (Table S1). We see that on the imaginary frequency axis the predicted permittivity spectra excellently agree with the true ones for the six materials. For $SiO_2$ (Figure 5(a)) and AlN (Figure 5(b)), two-step variation is seen in the permittivity spectra, which arise from poles in the ultraviolet and infrared regions, respectively, as mentioned before. For Si (Figure 5(c)) and Ge (Figure 5(d)), there is one-step variation. Pt and Au show that the permittivity steeply goes up, as the frequency decreases, which is the expected behavior from a Drude model.

### ***Correlation between the latent coordinates and the parameters of the predicted two-pole model***

Here, we show that the latent coordinates in the autoencoder as discussed in Figure 2(b), are correlated with the pole parameters in the predicted two-pole model. For this purpose, for the $m^{th}$ input $N$-pole permittivity model in the $j^{th}$ material group, we consider the linear combination of the two latent coordinates $(Z_{1,j,m}, Z_{2,j,m})$:

$$S_{i,j,m} = \frac{cos(\theta_{i,j})}{\sqrt{2}} Z_{1,j,m} + \frac{sin(\theta_{i,j})}{\sqrt{2}} Z_{2,j,m}, \tag{3}$$

and study the correlation of $S_i$ with the $i^{th}$ element in the 4-vector of the pole parameters $(\omega_{01,eq}, \omega_{p1,eq}, \omega_{02,eq}, \omega_{p2,eq})$ in the corresponding predicted two-pole model as determined by the neural network described in the previous section. We emphasize that the parameters $\theta_{i,j}$’s are the same for all models in the same material group (i.e. there is no $m$ dependency of $\theta_{i,j}$.)

Figure 6(a) and 6(b) show the correlation of the two-dimensional latent coordinates in Figure 2(b) with the pole parameters of the two-pole model for permittivities. For each material group, we optimize the four parameters $\theta_{i,j}$ to minimize the spread of the data in the two-dimensional space of $S_{i,j,m}$ with one of the pole parameters. For each material group and each pole parameter, we fit the resulting spread of the data with a quadratic polynomial curve as a guide for visualization. (Details of the fit can be found in Table S6.) A perfect correlation is achieved when the spread of the data collapses to the curve. We see in Figure 6(a) and 6(b) that excellent correlation is achieved for the groups of Si, Ge, and Au. For the groups of $SiO_2$ and AlN, the correlation is excellent with the parameters of the poles in the infrared region and reasonable in the ultraviolet region. For the group of Pt, excellent correlation is seen for $\omega_{01,eq}$, and reasonable correlation is seen for $\omega_{p1,eq}$, $\omega_{02,eq}$, and $\omega_{p2,eq}$.

The very good correlations between the two latent coordinates and the pole parameters in the two-pole model provide a physical interpretation of the latent coordinates. Our results here also indicate that, for Casimir forces of multiple-pole materials, one can achieve a representation that has a lower dimension than that of the two-pole model (*32*) or the model in Ref. (*33*).

## Discussion and Conclusions

In our study we have chosen six representative materials. Since these materials cover the types of insulators, semiconductors, and conductors, we anticipate that the same conclusion of the existence of a two-dimensional representation is applicable for many other materials as well. In our calculation we have considered a range of $30nm$ to $300nm$ (*37*) for gap distance $d$. Excellent reconstruction of Casimir forces and material permittivities remains in a wider range of gap distance from $10nm$ to $1000nm$. (See Figures S3 and S4 with Table S7.)

The compact latent representation discovered here may be useful for engineering Casimir forces. For inverse design, one could search the two-dimensional latent space for a target force characteristic, and then map the optimal latent coordinates to pole parameters, and hence to candidate materials, using the decoder part of the network (i.e. the part of the network from the latent space to the output layer in Figure 1). For active control in systems where the dielectric response can be tuned in situ, for example by phase-change materials (*43*), carrier injection (*44*), or electrical gating (*45*), the material's influence on the Casimir force is captured by only two coordinates. A controller (*46*) would then need to estimate and steer only a two-dimensional state, using the decoder as a fast forward model. In both cases, the two-dimensional latent space could greatly simplify the required computation and optimization.

In conclusion, we have shown that in the parallel-plate geometry, the dependency of the Casimir force behavior on the gap distance and material permittivity spectra can be reconstructed only from a two-dimensional latent space, as discovered using an autoencoder. Our results may indicate more broadly the existence of low-dimensional description for a broad range of quantum fluctuation phenomena.

## Materials and Methods

Hyperparameters of neural networks are as follows.

The autoencoder in Figure 1 has $3$ hidden layers with each having $10$, $2$, and $10$ neurons. The learning rate is $0.002$, the number of epochs used in the training is $7 \times 10^6$, and the batch size is $M = 300$. The sigmoid function is selected as the activation function. Each of the input vector $\boldsymbol{X}$ and output vector $\widehat{\boldsymbol{X}}$ has $L = 20$ components.

The standard neural network in Figure 4 has $3$ hidden layers with each having $20$ neurons. The learning rate is $0.1$, the number of epochs used in the training is $5 \times 10^5$, and the batch size is $M = 300$. The sigmoid function is selected as the activation function. The input vector $\boldsymbol{X}$ has $L_I = 20$ components, and the output vector $\boldsymbol{Y}$ has $4$ components.

**Acknowledgments**

Prof. Fan’s contribution to this publication was as a consultant, and was not part of his Stanford duties or responsibilities.

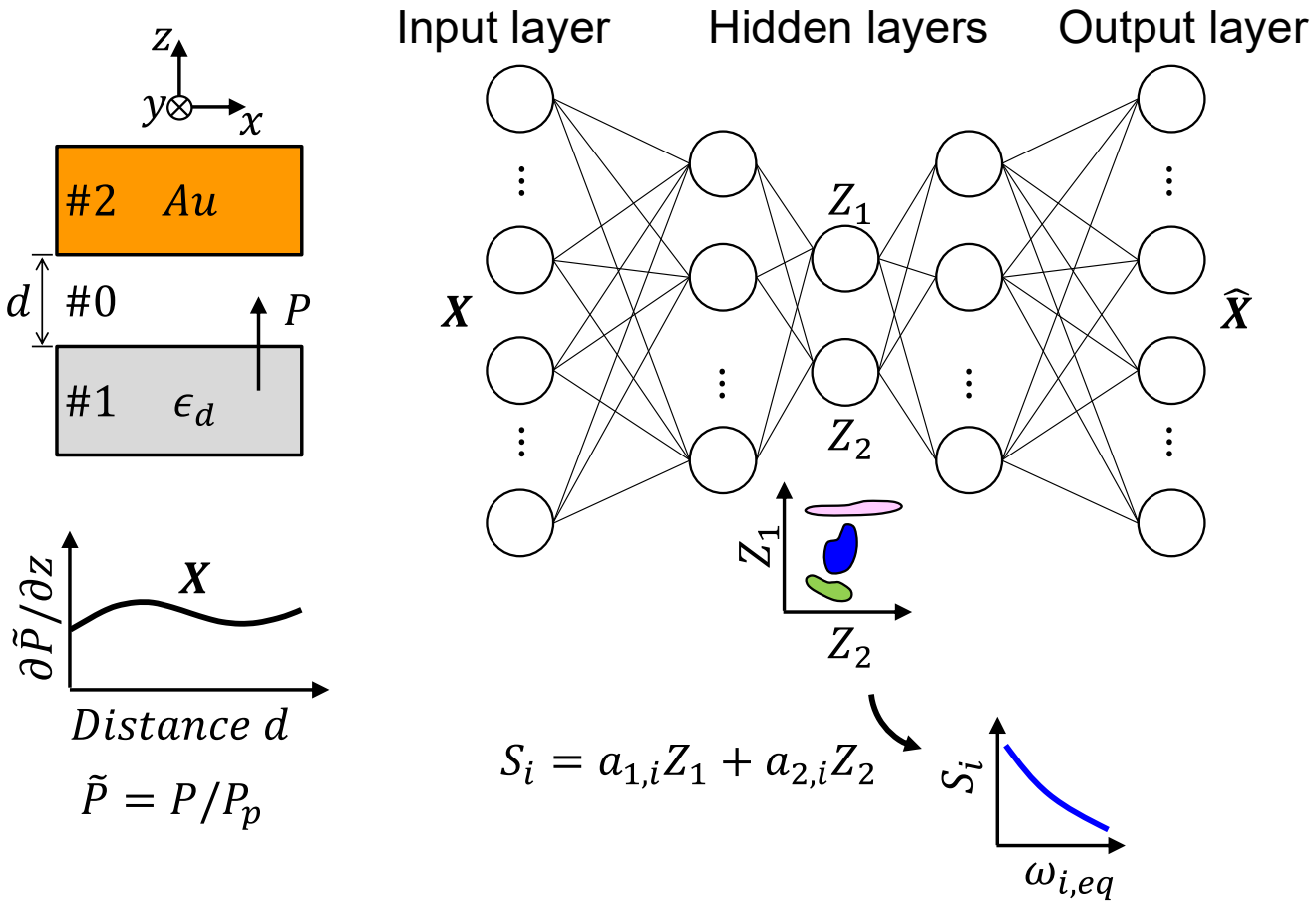

**Fig. 1. Autoencoder for Casimir forces.** Casimir forces $P$ are considered in the system consisting of a plate with permittivity $\epsilon_d(\omega)$ and a gold plate, separated by a vacuum gap distance $d$. The neural network architecture consists of an input layer ($L$-dimensional vector $\boldsymbol{X}$), several hidden layers, and output layer ($L$-dimensional vector $\hat{\boldsymbol{X}}$), where the hidden layers are symmetric and the middle layer has two neurons. The distance dependency of the differential normalized Casimir force $\frac{\partial \tilde{P}}{\partial z}$, with $\tilde{P} = P/P_P$ and $P_P = \frac{\hbar c \pi^2}{240 d^4}$, is used for $\boldsymbol{X}$**.** The differential force values can be reconstructed in the output layer as $\hat{\boldsymbol{X}}$, through the two neurons. The linear combination $S_i$ of two neurons’ magnitudes can envision correlation of the latent space with each of pole parameters and material groups.

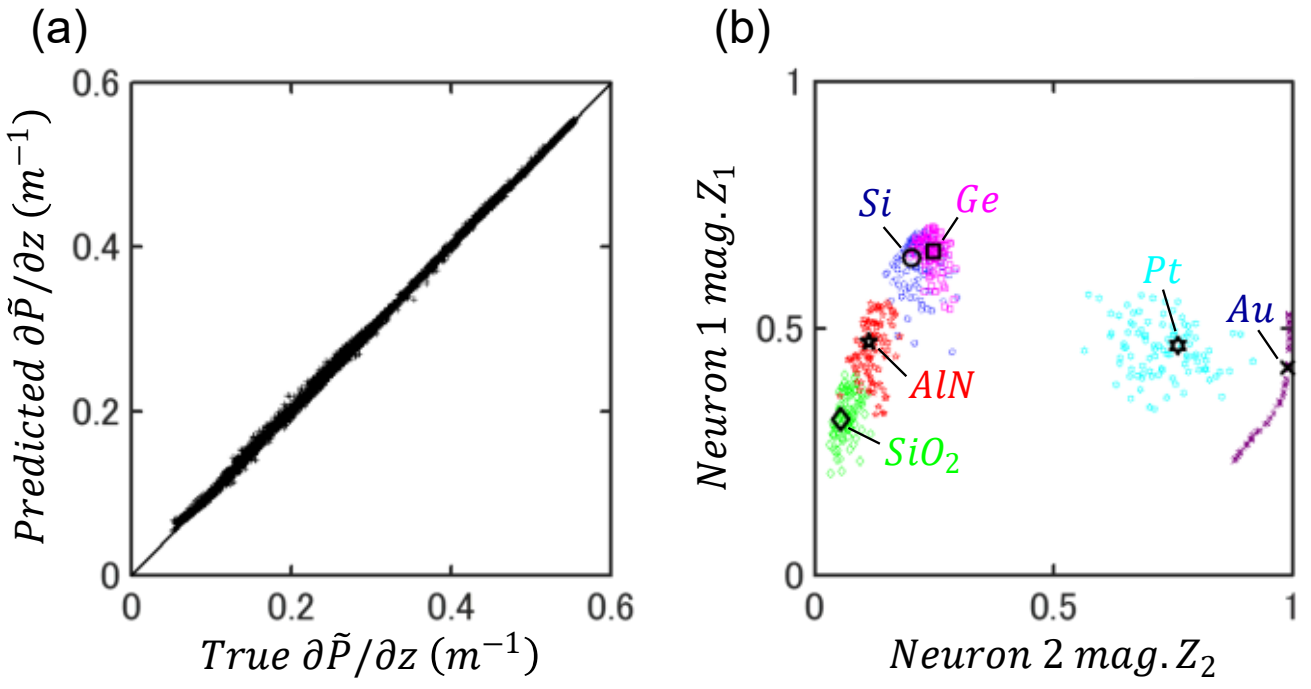

**Fig. 2. Prediction performance and classification in the autoencoder of Figure 1.** (**A**) Predicted and true differential normalized Casimir forces $\frac{\partial \tilde{P}}{\partial z}$. (RMSE: $0.0135m^{-1}$) (**B**) Magnitudes of the two neurons in the latent space. Large black symbols correspond to six materials; $SiO_2$ (diamond), AlN (pentagram), Si (circle), Ge (square), Pt (hexagram), and Au (cross). Small symbols correspond to the material groups with their permittivities varied around the material permittivity labeled by the same large symbol.

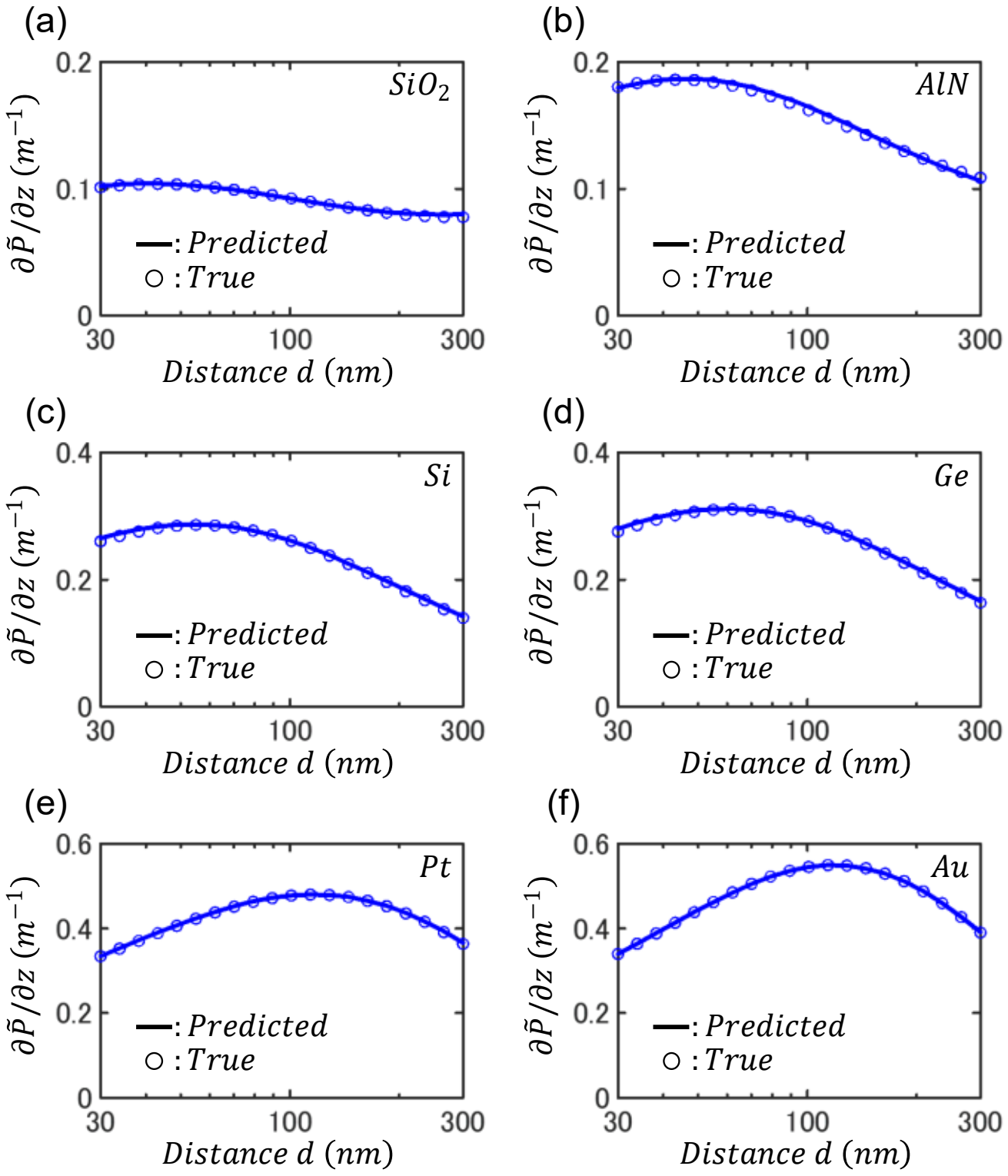

**Fig. 3. Differential normalized Casimir forces $\frac{\partial \tilde{P}}{\partial z}$ as a function of vacuum gap distance $d$ predicted by the autoencoder.** (**A**) $SiO_2$, (**B**) AlN, (**C**) Si, (**D**) Ge, (**E**) Pt, (**F**) Au. Solid lines and symbols represent predicted (reconstructed) differential forces $\widehat{\boldsymbol{X}}$ and true differential forces $\boldsymbol{X}$, respectively. Pole parameters of permittivities for the true forces are found in Table S1.

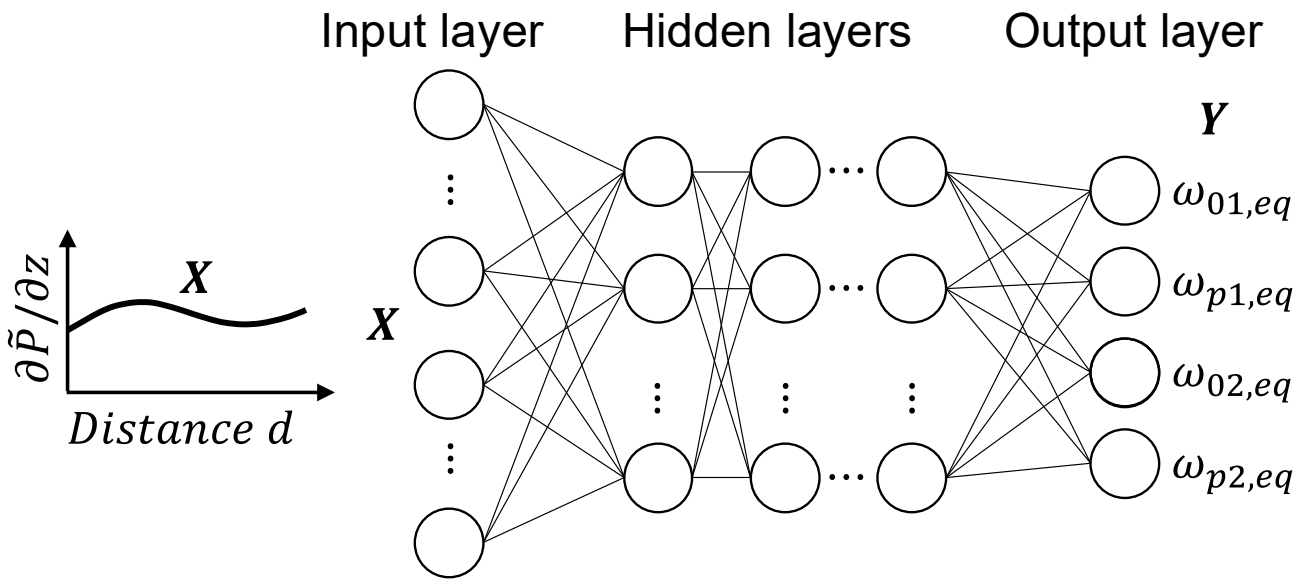

**Fig. 4. Standard neural network for retrieving equivalent pole parameters.** Differential normalized Casimir forces $\frac{\partial \tilde{P}}{\partial z}$ are input into the neural network, and lossless two-pole parameters $\omega_{01,ep}$, $\omega_{p1,ep}$, $\omega_{02,ep}$, and $\omega_{p2,ep}$ are predicted.

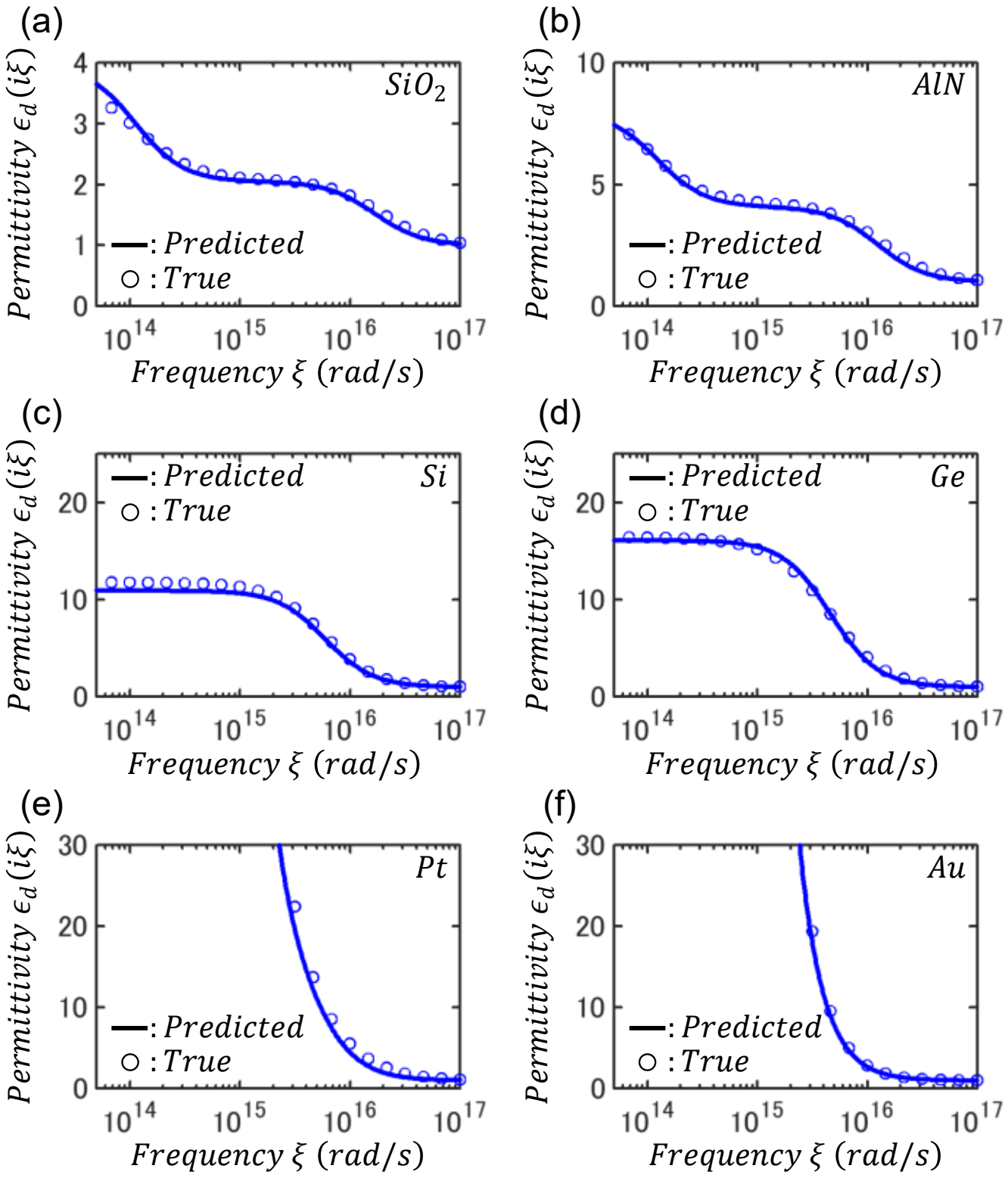

**Fig. 5. Permittivity spectra on the imaginary frequency axis for the six materials, predicted by the neural network of Figure 4.** (**A**) $SiO_2$, (**B**) AlN, (**C**) Si, (**D**) Ge, (**E**) Pt, (**F**) Au. Solid lines represent the predicted permittivity spectra that are obtained from Eq. (1) with the predicted equivalent two-pole parameters. Symbols represent the true permittivity spectra from Eq. (1) with pole numbers of $N_p = 8$ for $SiO_2$, 6 for AlN, 8 for Si, 9 for Ge, 6 for Pt, and 1 for Au. Those pole parameters are found in Tables S5 and S1, respectively.

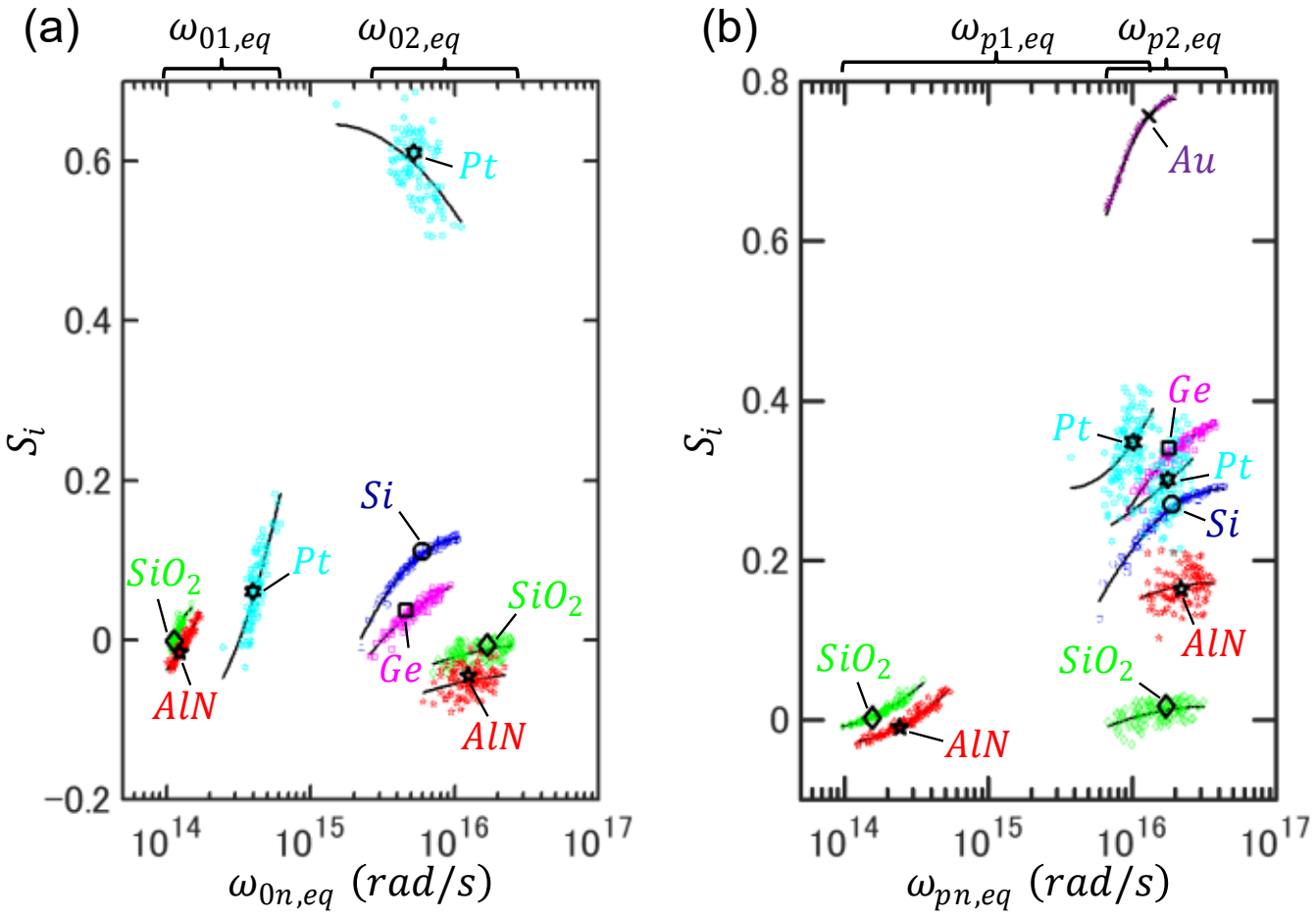

**Fig. 6. Correlation of the linear combination $S_i$ of two latent coordinates $(Z_1, Z_2)$ in Figure 2(b) with equivalent pole parameters obtained from the neural network of Figure 4.** (**A**) $S_i$ as a function of resonance frequencies $\omega_{01,eq}$ and $\omega_{02,eq}$. (**B**) $S_i$ as a function of plasma frequencies $\omega_{p1,eq}$ and $\omega_{p2,eq}$. Parameter $\theta_i$ is determined for each group of each material so that RMSE of the corresponding 100 data points from the corresponding quadratic polynomial curve $S_i = b_{1,i}\left[log\left(\omega_{i,eq}\right)\right]^2 + b_{2,i}log\left(\omega_{i,eq}\right) + b_{3,i}$ is minimized. The coefficients above are presented in Table S6.

# Supplementary Materials for

## Learning a Low-Dimensional Latent Space for Casimir Interactions

Hideo Iizuka,[1*] Shanhui Fan[2†]

Corresponding authors. Email: *hiizuka@mosk.tytlabs.co.jp
†shanhui@stanford.edu

**This PDF file includes:**

Figs. S1 to S4
Tables S1 to S7

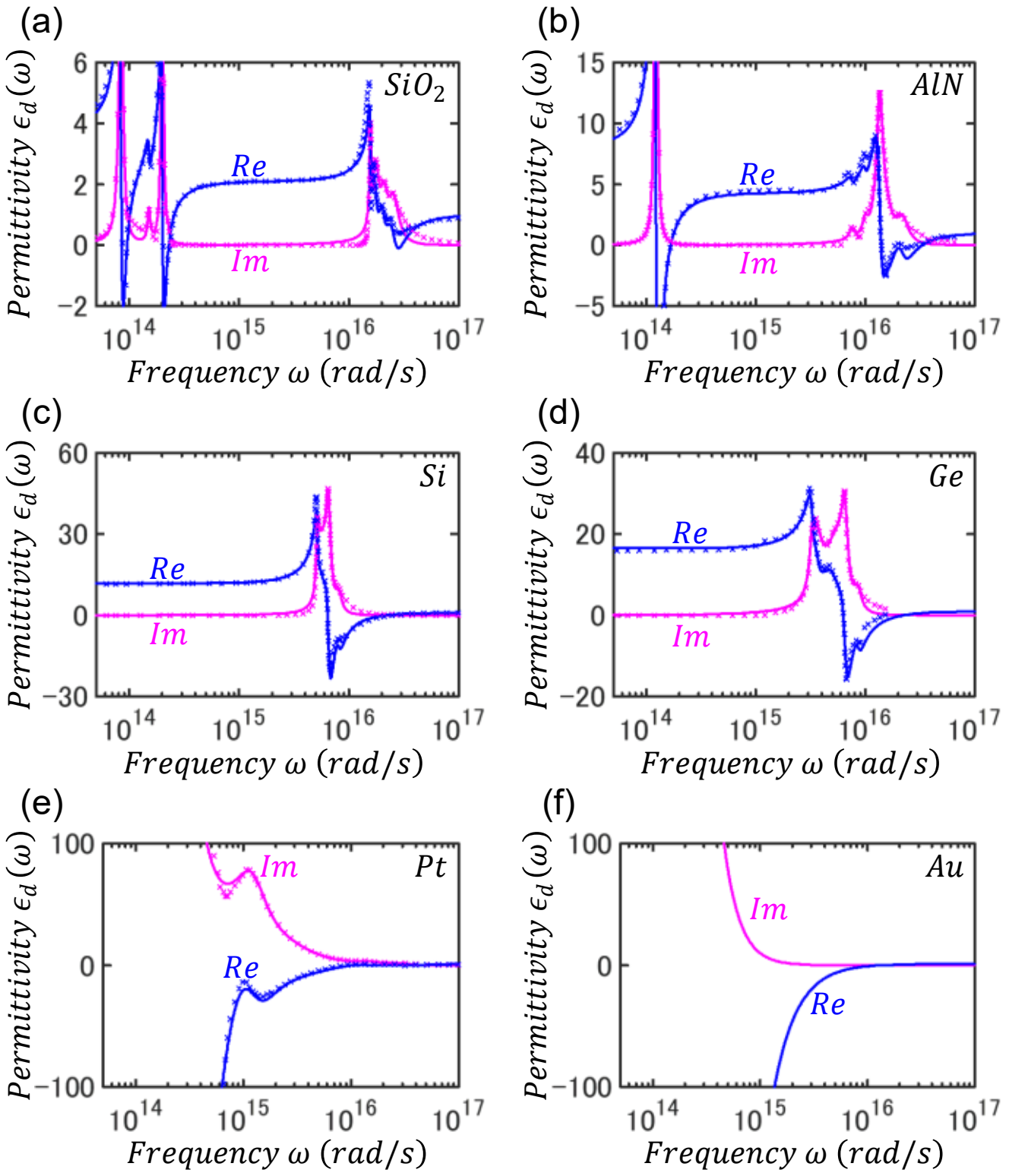

**Fig. S1. Permittivity spectra on the real frequency axis for six materials.** (**A**) $SiO_2$, (**B**) AlN, (**C**) Si, (**D**) Ge, (**E**) Pt, (**F**) Au. Blue and pink symbols represent the real and imaginary parts of measured permittivity spectra taken from Refs. (*39,40*). Blue and pink solid lines represent the fitting curves of the real and imaginary parts of the permittivity spectra that correspond to symbols in Figure 5. (See pole parameters in Table S1).

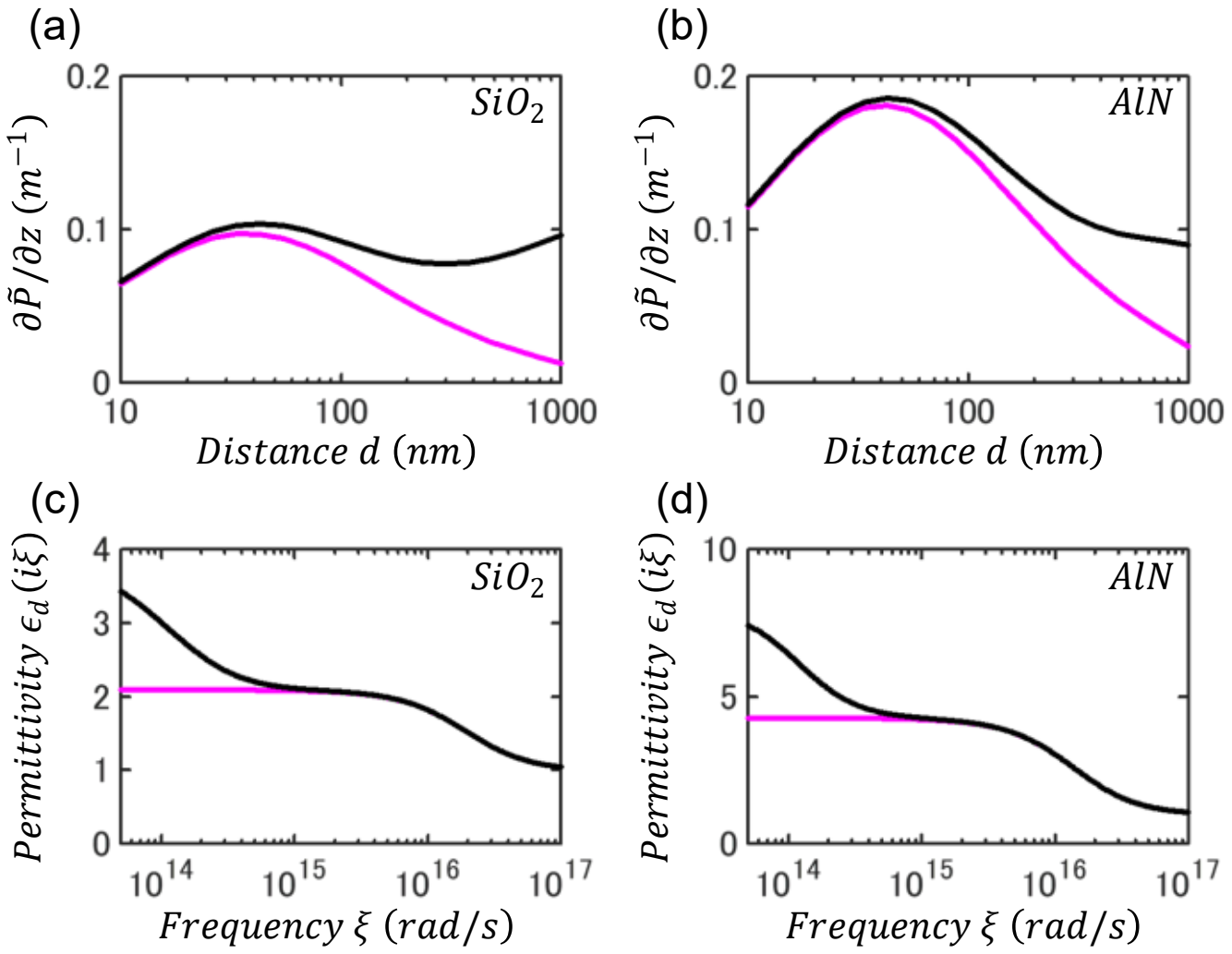

**Fig. S2. Effect of poles in the infrared region on differential normalized Casimir forces and permittivity spectra of $SiO_2$ and AlN.** In each graph, black lines represent realistic cases. Pink lines represent corresponding hypothetical cases, where poles in the infrared region are taken out. The pole parameters are presented in Table S3. (**A**) Differential forces for $SiO_2$. (**B**) Differential forces for AlN. (**C**) Permittivity spectra for $SiO_2$. (**D**) Permittivity spectra for AlN.

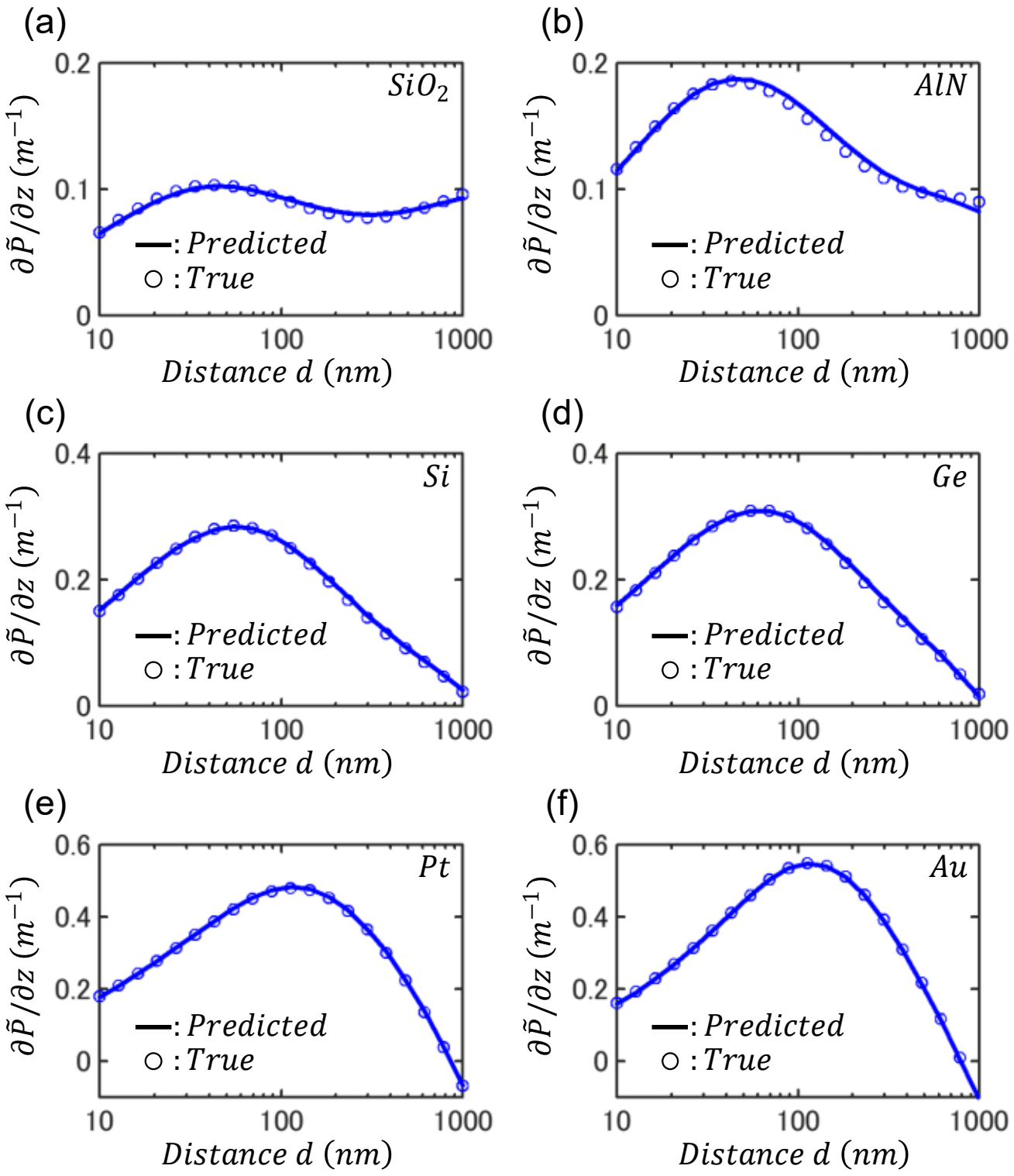

**Fig. S3. Differential normalized Casimir forces $\frac{\partial \tilde{P}}{\partial z}$ with variation of vacuum gap distance $d$ from $10nm$ to $1000nm$.** (**A**) $SiO_2$, (**B**) AlN, (**C**) Si, (**D**) Ge, (**E**) Pt, (**F**) Au. Solid lines and symbols represent predicted (reconstructed) differential forces $\hat{\boldsymbol{X}}$ and true differential forces $\boldsymbol{X}$, respectively. The hyperparameters of the autoencoder architecture of Figure 1 are the same as those in the section of Materials and Methods, except that the learning rate is $0.004$ and the number of epochs used in the training is $9 \times 10^6$.

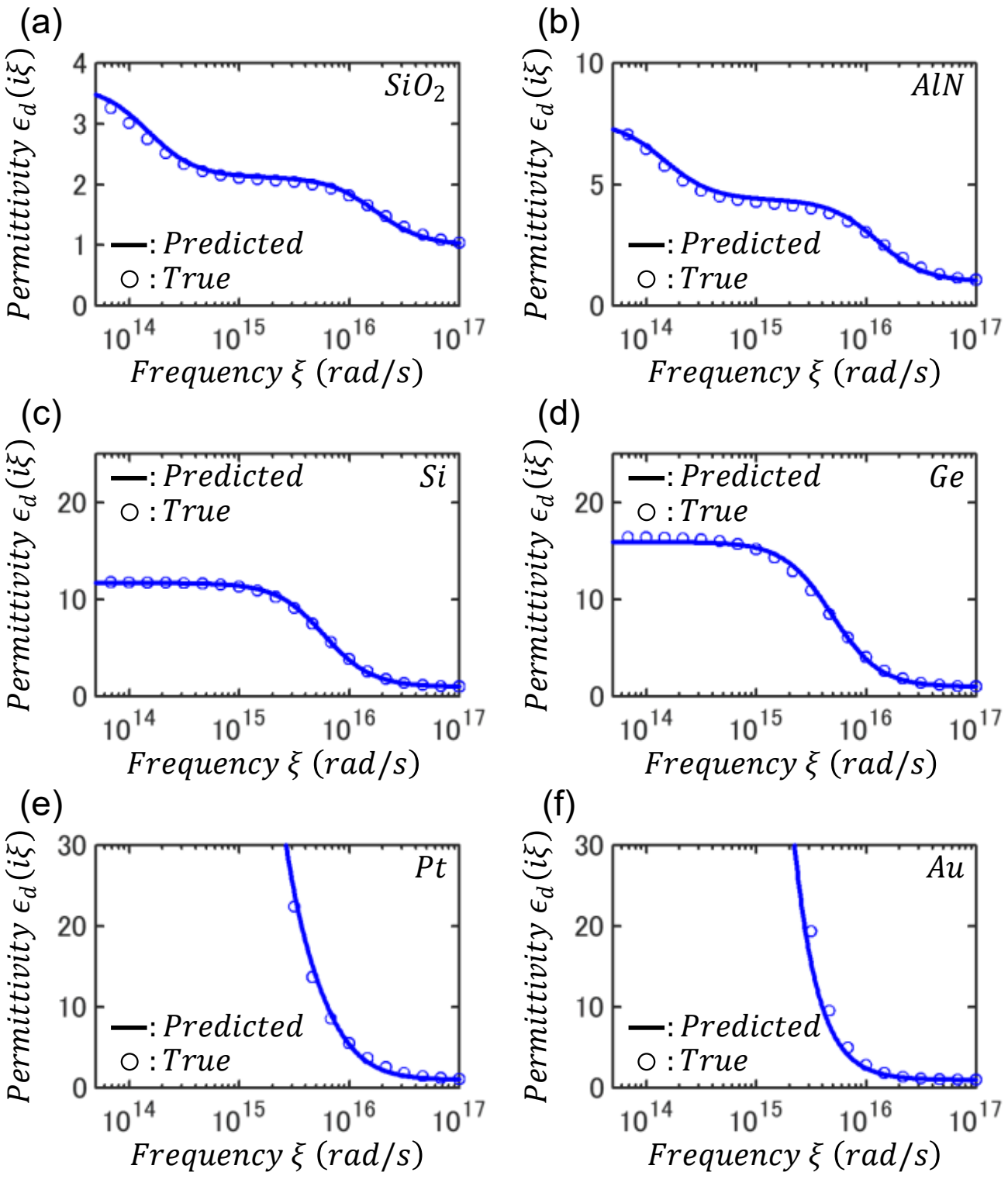

**Fig. S4. Permittivity spectra on the imaginary frequency axis for the six materials in the case that the vacuum gap distance $d$ is varied from $10nm$ to $1000nm$.** (**A**) $SiO_2$, (**B**) AlN, (**C**) Si, (**D**) Ge, (**E**) Pt, (**F**) Au. Solid lines represent the predicted permittivity spectra that are obtained from Eq. (1) with the predicted equivalent two-pole parameters in Table S7. Symbols represent the true permittivity spectra from Eq. (1) with poles in Table S1. The hyperparameters of the standard neural network of Figure 4 are the same as those in the section of Materials and Methods, except that the number of epochs used in the training is $1 \times 10^6$.

**Table S1. Pole parameters of permittivities in Eq. (1) for six materials.**

| Parameter | Material | | | | | |
| --- | --- | --- | --- | --- | --- | --- |
| $(10^{15}\ rad/s)$ | $SiO_2$ | AlN | Si | Ge | Pt | Au |
| $\omega_{01}$ | 0.084 | 0.122 | 5.2 | 3.3 | 0 | 0 |
| $\omega_{p1}$ | 0.084 | 0.235 | 6.3 | 4.4 | 8.5 | 13.7 |
| $\gamma_1$ | 0.008 | 0.00483 | 0.35 | 0.45 | 0.1 | 0.0532 |
| $\omega_{02}$ | 0.151 | 7.5 | 5.42 | 3.6 | 1.25 | - |
| $\omega_{p2}$ | 0.04 | 2.3 | 4 | 3.4 | 8.2 | - |
| $\gamma_2$ | 0.01 | 1 | 0.5 | 0.7 | 1.1 | - |
| $\omega_{03}$ | 0.2 | 10 | 5.58 | 3.7 | 3 | - |
| $\omega_{p3}$ | 0.155 | 3.9 | 3.7 | 2.8 | 18 | - |
| $\gamma_3$ | 0.012 | 1.3 | 0.6 | 0.6 | 7 | - |
| $\omega_{04}$ | 0.225 | 13.7 | 5.65 | 3.85 | 15 | - |
| $\omega_{p4}$ | 0.02 | 19 | 2 | 3.4 | 18.5 | - |
| $\gamma_4$ | 0.01 | 2.3 | 0.65 | 0.9 | 12 | - |
| $\omega_{05}$ | 15.7 | 16 | 5.72 | 4.3 | 21 | - |
| $\omega_{p5}$ | 5.7 | 10.5 | 5.2 | 6.3 | 14 | - |
| $\gamma_5$ | 0.7 | 4 | 0.8 | 1.5 | 12 | - |
| $\omega_{06}$ | 17.6 | 22 | 5.92 | 5.1 | 30 | - |
| $\omega_{p6}$ | 10.3 | 18 | 6.3 | 7.8 | 20 | - |
| $\gamma_6$ | 2.8 | 7 | 0.8 | 1.5 | 13 | - |
| $\omega_{07}$ | 20.9 | - | 6.48 | 5.8 | - | - |
| $\omega_{p7}$ | 9.3 | - | 14.9 | 9 | - | - |
| $\gamma_7$ | 3.5 | - | 0.85 | 1.5 | - | - |
| $\omega_{08}$ | 25.7 | - | 8.1 | 6.5 | - | - |
| $\omega_{p8}$ | 16.7 | - | 8 | 12.4 | - | - |
| $\gamma_8$ | 7.5 | - | 1.2 | 1.1 | - | - |
| $\omega_{09}$ | - | - | - | 8.6 | - | - |
| $\omega_{p9}$ | - | - | - | 8.3 | - | - |
| $\gamma_9$ | - | - | - | 1.6 | - | - |

**Table S2. Variation ranges of pole parameters of permittivities in Eq. (1) for material groups.** These parameters are used for training the autoencoder and obtaining the prediction results of Figures 2 and 3.

| Parameter $(10^{15}\ rad/s)$ | Material | | | | | | | | | | | |
|---|---|---|---|---|---|---|---|---|---|---|---|---|
| | $SiO_2$ | | AlN | | Si | | Ge | | Pt | | Au | |
| | Min. | Max. | Min. | Max. | Min. | Max. | Min. | Max. | Min. | Max. | Min. | Max. |
| $\omega_{01}$ | 0.0589 | 0.151 | 0.0858 | 0.219 | 1.59 | 10.3 | 0.997 | 6.6 | 0 | 0 | 0 | 0 |
| $\omega_{p1}$ | 0.03 | 0.215 | 0.0897 | 0.601 | 1.07 | 17.3 | 0.712 | 11.4 | 4.26 | 12.7 | 6.84 | 20.5 |
| $\gamma_1$ | 0.003 | 0.021 | 0.0018 | 0.0127 | 0.0565 | 0.952 | 0.0772 | 1.27 | 0.0267 | 0.212 | 0.0141 | 0.117 |
| $\omega_{02}$ | 0.0821 | 0.467 | 2.32 | 27.8 | 1.72 | 11.3 | 1.19 | 7.73 | 0.626 | 1.87 | - | - |
| $\omega_{p2}$ | 0.0127 | 0.166 | 0.376 | 10 | 0.778 | 11.9 | 0.761 | 9.78 | 2.41 | 17.5 | - | - |
| $\gamma_2$ | 0.0028 | 0.0428 | 0.174 | 4.02 | 0.0902 | 1.38 | 0.147 | 2.17 | 0.302 | 2.33 | - | - |
| $\omega_{03}$ | 0.112 | 0.627 | 3.19 | 32.1 | 1.89 | 11.8 | 1.39 | 7.79 | 1.53 | 9.34 | - | - |
| $\omega_{p3}$ | 0.0541 | 0.638 | 0.854 | 16.9 | 0.732 | 10.4 | 0.599 | 7.64 | 5.82 | 42.4 | - | - |
| $\gamma_3$ | 0.0045 | 0.0476 | 0.263 | 4.74 | 0.134 | 1.71 | 0.12 | 1.71 | 2.19 | 24.3 | - | - |
| $\omega_{04}$ | 0.121 | 0.642 | 4.79 | 37.9 | 2.01 | 11.9 | 1.62 | 7.93 | 8.01 | 39.5 | - | - |
| $\omega_{p4}$ | 0.0065 | 0.0666 | 4.86 | 41.5 | 0.425 | 5.65 | 0.777 | 9.87 | 5.76 | 40 | - | - |
| $\gamma_4$ | 0.0035 | 0.0376 | 0.639 | 7.06 | 0.131 | 1.83 | 0.235 | 2.59 | 3.58 | 43.5 | - | - |
| $\omega_{05}$ | 4.94 | 53.1 | 6.06 | 40.9 | 2.1 | 12 | 1.87 | 9.33 | 12.5 | 51.2 | - | - |
| $\omega_{p5}$ | 1.03 | 22.7 | 2.71 | 34 | 1.09 | 14.4 | 1.81 | 18.4 | 4.17 | 31.9 | - | - |
| $\gamma_5$ | 0.129 | 2.99 | 0.82 | 13.5 | 0.184 | 2.17 | 0.416 | 4.59 | 4.32 | 40.9 | - | - |
| $\omega_{06}$ | 5.9 | 54.6 | 9.64 | 61.3 | 2.2 | 12.2 | 2.45 | 11.9 | 18.8 | 77.7 | - | - |
| $\omega_{p6}$ | 2.14 | 36.2 | 4.91 | 46.1 | 1.18 | 17.9 | 2.59 | 26.1 | 7.93 | 44.6 | - | - |
| $\gamma_6$ | 0.618 | 11.4 | 2.24 | 24.7 | 0.185 | 2.4 | 0.552 | 4.47 | 4.32 | 41.8 | - | - |
| $\omega_{07}$ | 8.29 | 68.2 | - | - | 2.55 | 14.1 | 3.24 | 14.8 | - | - | - | - |
| $\omega_{p7}$ | 2.57 | 33.1 | - | - | 4.28 | 42.4 | 3.6 | 25.2 | - | - | - | - |
| $\gamma_7$ | 1.1 | 13.1 | - | - | 0.236 | 2.74 | 0.476 | 5.51 | - | - | - | - |
| $\omega_{08}$ | 10.4 | 78.6 | - | - | 4.22 | 21.8 | 3.67 | 15.7 | - | - | - | - |
| $\omega_{p8}$ | 4.9 | 45 | - | - | 2.58 | 27 | 4.77 | 39.2 | - | - | - | - |
| $\gamma_8$ | 1.62 | 28.5 | - | - | 0.369 | 4.18 | 0.336 | 3.85 | - | - | - | - |
| $\omega_{09}$ | - | - | - | - | | - | 6.07 | 24.4 | - | - | - | - |
| $\omega_{p9}$ | - | - | - | - | - | - | 3.59 | 32.6 | - | - | - | - |
| $\gamma_9$ | - | - | - | - | - | - | 0.752 | 5.44 | - | - | - | - |

**Table S3. Pole parameters of permittivities of hypothetical $SiO_2$ and AlN for Figure S2, where poles in the infrared region are taken out.** As a reference, pole parameters of permittivities in Table S1 for $SiO_2$ and AlN are presented.

| Parameter<br>$(10^{15}\ rad/s)$ | $SiO_2$<br>(Table S1) | Hypothetical $SiO_2$<br>without IR poles | AlN<br>(Table S1) | Hypothetical AlN<br>without IR pole |
| --- | --- | --- | --- | --- |
| $\omega_{01}$ | 0.084 | 0 | 0.122 | 0 |
| $\omega_{p1}$ | 0.084 | 0 | 0.235 | 0 |
| $\gamma_1$ | 0.008 | 0 | 0.00483 | 0 |
| $\omega_{02}$ | 0.151 | 0 | 7.5 | 7.5 |
| $\omega_{p2}$ | 0.04 | 0 | 2.3 | 2.3 |
| $\gamma_2$ | 0.01 | 0 | 1 | 1 |
| $\omega_{03}$ | 0.2 | 0 | 10 | 10 |
| $\omega_{p3}$ | 0.155 | 0 | 3.9 | 3.9 |
| $\gamma_3$ | 0.012 | 0 | 1.3 | 1.3 |
| $\omega_{04}$ | 0.225 | 0 | 13.7 | 13.7 |
| $\omega_{p4}$ | 0.02 | 0 | 19 | 19 |
| $\gamma_4$ | 0.01 | 0 | 2.3 | 2.3 |
| $\omega_{05}$ | 15.7 | 15.7 | 16 | 16 |
| $\omega_{p5}$ | 5.7 | 5.7 | 10.5 | 10.5 |
| $\gamma_5$ | 0.7 | 0.7 | 4 | 4 |
| $\omega_{06}$ | 17.6 | 17.6 | 22 | 22 |
| $\omega_{p6}$ | 10.3 | 10.3 | 18 | 18 |
| $\gamma_6$ | 2.8 | 2.8 | 7 | 7 |
| $\omega_{07}$ | 20.9 | 20.9 | - | - |
| $\omega_{p7}$ | 9.3 | 9.3 | - | - |
| $\gamma_7$ | 3.5 | 3.5 | - | - |
| $\omega_{08}$ | 25.7 | 25.7 | - | - |
| $\omega_{p8}$ | 16.7 | 16.7 | - | - |
| $\gamma_8$ | 7.5 | 7.5 | - | - |

**Table S4. Variation ranges of pole parameters of a lossless two-pole Lorentz model.** These parameters are used for randomly generating $2400$ permittivity spectra to train the standard neural network of Figure 4 for obtaining the prediction results of Figure 5.

| Parameter $(10^{15}\ rad/s)$ | Min. | Max. |
| --- | --- | --- |
| $\omega_{01,eq}$ | 0.008 | 1.04 |
| $\omega_{p1,eq}$ | 0.001 | 30.3 |
| $\omega_{02,eq}$ | 0.01 | 31.6 |
| $\omega_{p2,eq}$ | 4.03 | 49.3 |

**Table S5. Equivalent pole parameters of the lossless two-pole Lorentz model for six materials.** These parameters are obtained from the standard neural network of Figure 4, and used for obtaining results of Figure 5.

| Parameter | Material | | | | | |
| --- | --- | --- | --- | --- | --- | --- |
| $(10^{15}\ rad/s)$ | $SiO_2$ | AlN | Si | Ge | Pt | Au |
| $\omega_{01,eq}$ | 0.113 | 0.124 | 0.0128 | 0.0118 | 0.398 | 0.0087 |
| $\omega_{p1,eq}$ | 0.157 | 0.244 | 0.0018 | 0.0015 | 10.1 | 0.0012 |
| $\omega_{02,eq}$ | 16.8 | 12.4 | 5.95 | 4.62 | 5.2 | 0.0129 |
| $\omega_{p2,eq}$ | 17.2 | 21.9 | 18.8 | 18 | 17.7 | 13.1 |

# Table S6. Parameters of Eq. (3) and the quadratic polynomial form in the caption of Figure 6 with RMSE.

| Parameter | | Material | | | | | |
|---|---|---|---|---|---|---|---|
| | | $SiO_2$ | AlN | Si | Ge | Pt | Au |
| $\omega_{01,eq}$ | $\theta(rad)$ | 1.75 | 1.85 | - | - | -0.454 | - |
| | $b_1$ | -1.56 | 0.318 | - | - | 0.551 | - |
| | $b_2$ | 44.4 | -8.66 | - | - | -15.5 | - |
| | $b_3$ | -315 | 59 | - | - | 109 | - |
| | $RMSE$ | 0.0043 | 0.0055 | - | - | 0.0257 | - |
| $\omega_{p1,eq}$ | $\theta(rad)$ | 1.73 | 1.83 | - | - | 0.035 | - |
| | $b_1$ | 0.114 | 0.103 | - | - | 0.286 | - |
| | $b_2$ | -3.15 | -2.85 | - | - | -8.9 | - |
| | $b_3$ | 21.8 | 19.8 | - | - | 69.5 | - |
| | $RMSE$ | 0.003 | 0.0047 | - | - | 0.0317 | - |
| $\omega_{02,eq}$ | $\theta(rad)$ | -1.43 | -1.47 | -1.03 | -1.13 | 0.768 | - |
| | $b_1$ | -0.0364 | -0.0306 | -0.258 | -0.112 | -0.155 | - |
| | $b_2$ | 1.22 | 1.02 | 8.29 | 3.67 | 4.71 | - |
| | $b_3$ | -10.2 | -8.56 | -66.4 | -29.9 | -35.1 | - |
| | $RMSE$ | 0.0105 | 0.0156 | 0.0034 | 0.006 | 0.0333 | - |
| $\omega_{p2,eq}$ | $\theta(rad)$ | -1.33 | 1.31 | -0.663 | -0.454 | -0.052 | 1.27 |
| | $b_1$ | -0.0479 | -0.0671 | -0.189 | -0.192 | 0.0542 | -0.643 |
| | $b_2$ | 1.59 | 2.22 | 6.28 | 6.43 | -1.6 | 21 |
| | $b_3$ | -13.1 | -18.3 | -51.9 | -53.5 | 12 | -170 |
| | $RMSE$ | 0.0105 | 0.0213 | 0.0058 | 0.0065 | 0.0346 | 0.0032 |

**Table S7. Equivalent pole parameters of the lossless two-pole Lorentz model for six materials in the case that the vacuum gap distance $d$ is varied from $10nm$ to $1000nm$.** These parameters are obtained from the standard neural network of Figure 4, and used for obtaining results of Figure S4.

| Parameter | Material | | | | | |
| --- | --- | --- | --- | --- | --- | --- |
| $(10^{15}\ rad/s)$ | $SiO_2$ | AlN | Si | Ge | Pt | Au |
| $\omega_{01,eq}$ | 0.15 | 0.148 | 0.0124 | 0.0136 | 0.347 | 0.0082 |
| $\omega_{p1,eq}$ | 0.184 | 0.265 | 0.0012 | 0.0013 | 11 | 0.0012 |
| $\omega_{02,eq}$ | 17.5 | 12.7 | 5.92 | 4.88 | 5.04 | 0.0123 |
| $\omega_{p2,eq}$ | 18.5 | 23.4 | 19.4 | 18.9 | 20 | 12.1 |